\documentclass[10pt,journal,twoside,final]{IEEEtran}

\usepackage{amsmath,amsfonts,amssymb}
\usepackage{algorithmic}
\usepackage{algorithm}
\usepackage{array}
\usepackage[caption=false,font=footnotesize,labelfont=rm,textfont=rm]{subfig}
\usepackage{booktabs}
\usepackage{tabularx}
\usepackage{textcomp}
\usepackage{stfloats}
\usepackage{url}
\usepackage{verbatim}
\usepackage{graphicx}
\usepackage{mathrsfs}
\usepackage{cite}
\usepackage{color}
\usepackage{multirow}
\usepackage{xcolor}
\usepackage{dsfont}

\newcommand{\featres}{\text{DeDom}}
\newcommand{\featmicro}{\text{CSI-RFF}}
\newcommand{\featraw}{\text{Raw I/Q}}
\newcommand{\featlogspec}{\text{LogSpec}}
\newcommand{\featfft}{\text{FFT}}
\newcommand{\augdmix}{\text{DriftMix}}
\newcommand{\stdce}{\text{Standard CE}}

\begin{document}
\bstctlcite{IEEEexample:BSTcontrol}

\title{Channel-Robust Radio Frequency Fingerprinting Using Low-Cost Commodity Wi-Fi Chips}

\author{Rui~Pan,
    Guanxiong~Shen,~\IEEEmembership{Member,~IEEE},
    Haomin~Wang,
    Xiaoyu~Zhao,~\IEEEmembership{Member,~IEEE},
    Linning~Peng,~\IEEEmembership{Member,~IEEE},
    Liquan~Chen,~\IEEEmembership{Senior~Member,~IEEE}%
	\thanks{Manuscript received xxx; revised xxx; accepted xxx. Date of publication xxx; date of current version xxx. The review of this paper was coordinated by xxx. 
    \textit{(Corresponding author: Guanxiong Shen.)}}
    \thanks{R.~Pan, G.~Shen, X.~Zhao, L.~Peng, and L.~Chen are with the School of Cyber Science and Engineering, Southeast University, Nanjing 210096, China (e-mail: 230259649@seu.edu.cn; gxshen@seu.edu.cn; xy-zhao@seu.edu.cn; pengln@seu.edu.cn; lqchen@seu.edu.cn).}
    \thanks{H.~Wang is with the Key Laboratory of Universal Wireless Communications, Beijing University of Posts and Telecommunications, Beijing 100876, China (e-mail: wanghaomin@bupt.edu.cn).}

}

\maketitle

\begin{abstract}
Radio frequency fingerprint identification (RFFI) authenticates wireless devices at the physical layer by extracting device-specific transmitter impairments from received signals. However, two challenges limit its practical deployment in Wi-Fi networks. First, indoor multipath and temporal drift degrade generalization across locations and over time. Second, most systems use costly software-defined radios (SDRs) as prototypes, whereas low-cost commodity Wi-Fi chips suffer from stronger receiver impairments and higher noise floors that reduce identification performance. To address these challenges, we propose a channel-robust Wi-Fi RFFI framework for low-cost commodity receivers. Specifically, we design \featres{} (De-Dominant), a signal representation that equalizes the Wi-Fi preamble using dominant channel taps to suppress multipath while preserving transmitter impairments. We also design \augdmix{}, a training strategy that counters temporal drift via online augmentation along empirical drift directions across training recordings. Furthermore, we employ multi-receiver collaboration, which trains a shared classifier on pooled multi-receiver features and, at inference, averages per-packet class probabilities via soft fusion. We implement a collaborative receiver using three ESP32 boards based on low-cost Wi-Fi chips. Across 24 commodity Wi-Fi transmitters, it achieves up to 99.34\% identification accuracy, comparable to a high-end SDR prototype, while remaining robust to location and temporal variations.
\end{abstract}


\section{Introduction}\label{sec:introduction}

The rapid proliferation of wireless connectivity across consumer electronics, industrial systems, and Internet-of-Things (IoT) networks has substantially expanded the wireless attack surface~\cite{fei2023systematic,zhang2025physical}. Device authentication serves as the first line of defense against spoofing and unauthorized access. However, conventional schemes rely on software identifiers such as media access control (MAC) addresses, which are easily forged, or on cryptographic protocols, whose key distribution and management can be burdensome for low-cost devices. Once credentials are compromised, upper-layer protocols alone cannot verify the physical transmitter. 

Radio frequency fingerprint identification (RFFI) addresses the above gap as a lightweight physical-layer (PHY) authentication technique~\cite{brik2008wireless,danev2009physical,zhang2025physical}. Due to inevitable manufacturing tolerances, analog components in a transmitter's radio frequency (RF) front-end deviate slightly from nominal specifications, introducing unique hardware impairments such as in-phase and quadrature (I/Q) imbalance, power amplifier (PA) nonlinearity, and filter ripples. These subtle impairments accompany every transmission without affecting normal communication or requiring transmitter-side modification. To capture such intricate and nonlinear distortions, recent RFFI systems often employ deep learning models to extract discriminative device features directly from received baseband signals~\cite{merchant2018deep,sankhe2019no,shen2021radio,luo2025channel}.

Among wireless technologies, Wi-Fi is a primary target for RFFI due to its ubiquity in indoor and IoT deployments. Despite promising results in controlled settings~\cite{merchant2018deep,sankhe2019no,hanna2022wisig}, practical Wi-Fi RFFI remains vulnerable to both spatial multipath variations and temporal drift. In indoor environments, wideband multipath distorts Wi-Fi waveforms far more strongly than subtle transmitter impairments, causing neural networks to memorize location-specific channel characteristics rather than device fingerprints~\cite{al2020exposing}. Direct equalization with raw channel state information (CSI) removes channel distortions but also eliminates many transmitter impairments, which are absorbed into the channel estimate~\cite{kong2024csirff}. Beyond spatial channel changes, fluctuating ambient reflections and slowly varying transceiver front-end states alter received signal characteristics over time even at a fixed location~\cite{saeif2023day,huan2025llrf,yu2026multiphysics}. As a result, classifiers trained under standard supervised pipelines on a few single-location recordings easily overfit transient channel and environmental states, degrading accuracy over time and across unseen environments.

Receiver hardware cost and front-end impairments pose a second major barrier to practical deployment. Most existing RFFI systems rely on costly software-defined radio (SDR) platforms to capture raw baseband I/Q samples~\cite{brik2008wireless,merchant2018deep,sankhe2019no,hanna2022wisig,zhang2025physical}, limiting large-scale deployment. Although replacing dedicated SDRs with low-cost commercial off-the-shelf (COTS) Wi-Fi chips makes practical deployment economically viable, RFFI using commodity Wi-Fi transceivers as receivers remains largely unexplored, leaving a practical research gap. Unlike calibrated laboratory SDRs, inexpensive COTS receivers exhibit pronounced front-end impairments that mix with and obscure subtle transmitter fingerprints, degrading identification accuracy~\cite{shen2024towards}. Moreover, elevated noise floors lower the receive signal-to-noise ratio (SNR). Overcoming these receiver-side distortions and noise limitations without sacrificing affordability is essential for practical RFFI.

In this paper, we propose a channel-robust Wi-Fi RFFI framework that jointly addresses multipath propagation, temporal drift across recordings, and low-cost receiver constraints across the signal, training, and system levels. At the signal level, \featres{} (De-Dominant) estimates only the dominant delay taps from the long training field (LTF) and equalizes both the short training field (STF) and LTF at each receiver, removing dominant multipath while preserving complex-valued transmitter impairments. At the training level, \augdmix{} mitigates temporal drift by performing online feature augmentation with empirical drift matrices. These matrices are estimated from pooled multi-receiver features across separate training recordings and shared across legitimate transmitters, regularizing the classifier against cross-recording channel and environmental variations. At the system level, multi-receiver collaboration trains one shared classifier on pooled features from $R$ receivers to mitigate per-receiver bias, and applies soft fusion by averaging their per-packet class probabilities at inference. We implement and evaluate the framework on a low-cost testbed of three COTS ESP32 Wi-Fi receivers.
The main contributions of this work are summarized as follows:
\begin{itemize}
    \item We propose \featres{}, a channel-robust signal representation of the Wi-Fi preamble that estimates dominant channel taps from the LTF to equalize both the STF and LTF. It suppresses dominant indoor multipath while preserving complex-valued transmitter impairments across all 52 in-band subcarriers of both fields, including front-end filter ripples and PA-induced nonlinear STF spectral regrowth.
    \item We propose \augdmix{}, an online training strategy that regularizes classifiers against cross-recording channel and environmental variations. Its zero-mean empirical drift matrices are estimated from repeated multi-receiver recordings at a single training location and pooled across all transmitters to perturb mini-batch features online, which improves generalization to both later recordings and unseen locations.
    \item We design a multi-receiver collaborative inference protocol to overcome receiver front-end bias and low SNR on low-cost COTS Wi-Fi chips. Training one shared classifier on pooled multi-receiver residuals and applying soft fusion over per-packet class probabilities yields consistent gains as more receivers collaborate, reaching an accuracy gain of up to 22.30\% on low-SNR links.
    \item We implement a low-cost hardware prototype using three closely spaced ESP32-C5 receivers to accurately identify 24 commercial ESP32-C5 transmitters. Trained on three recordings at a single 2\,m line-of-sight (LoS) location, the system achieves 99.34\% same-location accuracy on a later recording and remains above 95.5\% across separate days up to eight days from training without retraining. It generalizes across six LoS and non-line-of-sight (NLoS) scenarios, outperforming the strongest baseline by up to 18.51\% in NLoS. Given the same number of training samples, this low-cost prototype exceeds a high-end NI USRP-2974 SDR by 2.22\% in mean LoS accuracy and stays within 2.12\% of the SDR across all six scenarios.
\end{itemize}

\textbf{The dataset and source code will be made publicly available upon acceptance of this paper.}

The rest of this paper is organized as follows. Section~\ref{sec:preliminaries} introduces the Wi-Fi RFFI signal model and problem statement. Section~\ref{sec:system_overview} presents an overview of the proposed framework, and Section~\ref{sec:methodology} elaborates on \featres{} feature extraction, \augdmix{} augmentation, the classifier backbone, and multi-receiver collaborative inference. Section~\ref{sec:exp_eval} describes the testbed implementation and experimental results. Section~\ref{sec:related_work} reviews related work, and Section~\ref{sec:conclusion} concludes the paper.

\section{Preliminaries}\label{sec:preliminaries}

This section introduces the Wi-Fi RFFI signal model in Section~\ref{sec:rff_model} and formulates the cross-environment multi-receiver identification problem in Section~\ref{sec:limitations}.

\subsection{Wi-Fi RFFI System}\label{sec:rff_model}

\begin{figure}[!t]
    \centering
    \subfloat[]{\includegraphics[width=3.4in]{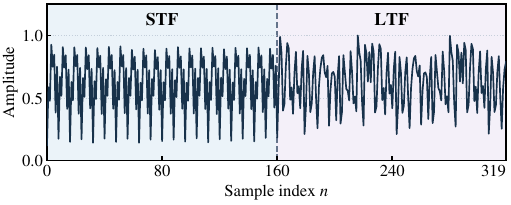}}\\[-1ex]
    \subfloat[]{\includegraphics[width=1.7in]{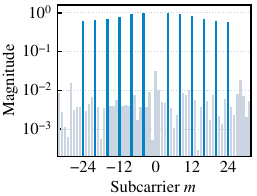}}
    \subfloat[]{\includegraphics[width=1.7in]{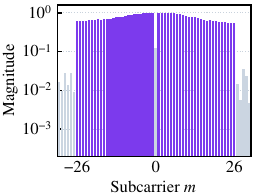}}
    \caption{Structure of the IEEE 802.11a/g legacy preamble. (a) Time-domain waveform. (b) STF active and null subcarriers. (c) LTF occupied subcarriers.}
    \label{fig:preamble_structure}
\end{figure}

Consider a wireless network with $K$ legitimate Wi-Fi transmitters, i.e., devices under test (DUTs). Closed-set RFFI supports PHY authentication by formulating transmitter identification as a $K$-class classification problem over received baseband signals~\cite{sankhe2019no,shen2021radio,kong2024csirff,zhang2025physical}. To prevent the classifier from exploiting frame-specific protocol headers or payload bits, fingerprints are extracted exclusively from the fixed STF and LTF of the IEEE 802.11a/g legacy preamble. At a baseband sampling rate of $f_s = 20$\,MHz, each field spans 160 samples, yielding 320 samples in total. In the time domain, the STF comprises ten repeated 16-sample short training symbols, followed by the LTF with a 32-sample guard interval and two identical 64-sample long training symbols (Fig.~\ref{fig:preamble_structure}(a)).

In the frequency domain, a 64-point fast Fourier transform (FFT) across the 20\,MHz channel spans subcarrier indices $m \in \{-32,\dots,31\}$, of which 52 in-band subcarriers indexed by $\mathcal{M}_{\mathrm{occ}} = \{-26,\dots,-1\}\cup\{1,\dots,26\}$ are occupied. Whereas the LTF modulates all 52 subcarriers in $\mathcal{M}_{\mathrm{occ}}$ as shown in Fig.~\ref{fig:preamble_structure}(c), the STF modulates only a 12-subcarrier subset $\mathcal{M}_{\mathrm{STF}} = \{\pm4,\pm8,\dots,\pm24\}$, termed the active STF subcarriers, leaving the remaining 40 subcarriers in $\mathcal{M}_{\mathrm{occ}}\setminus\mathcal{M}_{\mathrm{STF}}$ unmodulated at the transmitter. In the received STF spectrum of Fig.~\ref{fig:preamble_structure}(b), however, these nominally unmodulated subcarriers, referred to hereafter as null STF subcarriers, carry non-zero energy induced by thermal noise and nonlinear transmitter hardware impairments~\cite{xie2025channel2channel,xie2025spectral}.

Let $s[n]$ for $n \in \{0,\dots,319\}$ denote the ideal transmitted baseband preamble. Each captured packet undergoes synchronization, STF- and LTF-based carrier frequency offset (CFO) compensation, and root-mean-square (RMS) power normalization. The preprocessed baseband preamble received from transmitter $k \in \{1,\dots,K\}$ at receiver $r$ is modeled as
\begin{equation}
    y_{k,r}[n] = \mathcal{G}_r\!\left(h_{k,r}[n] * \mathcal{T}_k(s[n])\right) + w_{k,r}[n],
    \label{eq:rx_signal_model}
\end{equation}
\noindent where $*$ denotes linear convolution, $\mathcal{T}_k(\cdot)$ represents the aggregate hardware impairments of transmitter $k$, $h_{k,r}[n]$ is the multipath channel impulse response between transmitter $k$ and receiver $r$, $\mathcal{G}_r(\cdot)$ models the RF front-end impairments of receiver $r$, and $w_{k,r}[n]$ is additive white Gaussian noise (AWGN) at receiver $r$. CFO compensation removes the temperature-sensitive oscillator offset between the transmitter and receiver~\cite{shen2021radio}, while RMS power normalization removes location-dependent signal strength variations~\cite{shen2024towards}.

A conventional deep learning-based RFFI protocol comprises training and inference stages~\cite{shen2024towards,zhang2025physical}. During training, $N$ labeled preamble representations $\{ (\mathbf{X}_i, \ell_i) \}_{i=1}^N$ with ground-truth labels $\ell_i \in \{1,\dots,K\}$ are extracted from $y_{k,r}[n]$. A one-dimensional convolutional neural network (1D-CNN) $f_\Theta(\cdot)$ parameterized by $\Theta$ maps each input $\mathbf{X}$ to class logits $\mathbf{z} \in \mathbb{R}^K$ and softmax probabilities $p_k(\mathbf{X}; \Theta) = \exp(z_k) / \sum_{j=1}^K \exp(z_j)$. Standard supervised training with cross-entropy loss, denoted \stdce{}, optimizes the network parameters $\Theta$ by minimizing
\begin{equation}
    \mathcal{L}_{\mathrm{CE}}(\Theta) = - \frac{1}{N} \sum_{i=1}^N \sum_{k=1}^K \mathds{1}(\ell_i = k) \log p_k(\mathbf{X}_i; \Theta),
    \label{eq:cross_entropy_loss}
\end{equation}
\noindent where $\mathds{1}(\cdot)$ denotes the indicator function. In the inference stage, a newly captured preamble is assigned to $\hat{\ell} = \arg\max_{k} p_k(\mathbf{X}; \Theta^*)$ using the trained parameters $\Theta^*$.

\subsection{Problem Statement}\label{sec:limitations}

Consider $C$ labeled training recordings collected at a single training location across $R$ low-cost receivers, and an unlabeled packet captured during inference in an unseen environment with altered channels $\{h_{k,r}'[n]\}_{r=1}^R$. This distribution shift between training and inference prevents standard supervised training under~\eqref{eq:cross_entropy_loss} from reliably isolating $\mathcal{T}_k(\cdot)$ in~\eqref{eq:rx_signal_model} due to two groups of coupled challenges.

\textbf{Multipath Channels and Temporal Drift.} Because $h_{k,r}[n]$ is convolved with $\mathcal{T}_k(s[n])$ in~\eqref{eq:rx_signal_model}, the received signal is dominated by indoor multipath rather than by the minute hardware impairments, whereas direct equalization with raw CSI removes much of $\mathcal{T}_k(\cdot)$ along with $h_{k,r}[n]$. Furthermore, temporal variations arise across separate recordings $c \in \{1,\dots,C\}$ as ambient reflections, link conditions, and transceiver operating states fluctuate over time, causing $f_\Theta(\cdot)$ trained with~\eqref{eq:cross_entropy_loss} to overfit transient recording states rather than device-specific hardware signatures.

\textbf{Low-Cost Receiver Constraints.} In~\eqref{eq:rx_signal_model}, the receiver front-end response $\mathcal{G}_r(\cdot)$ acts directly on $h_{k,r}[n] * \mathcal{T}_k(s[n])$, mixing receiver-specific impairments with the transmitter fingerprint~\cite{shen2024towards}. On a low-cost COTS chip, pronounced front-end impairments $\mathcal{G}_r(\cdot)$ and elevated thermal noise $w_{k,r}[n]$ make single-receiver predictions $p_k(\mathbf{X}; \Theta^*)$ unreliable. Practical cross-environment identification therefore requires suppressing dominant multipath while preserving fine transmitter impairments, regularizing $f_\Theta(\cdot)$ against temporal drift, and collaboratively fusing multi-receiver observations $\{y_{k,r}[n]\}_{r=1}^R$ at low hardware cost.
\section{System Overview}\label{sec:system_overview}

\begin{figure*}[!t]
    \centering
    \includegraphics[width=\linewidth]{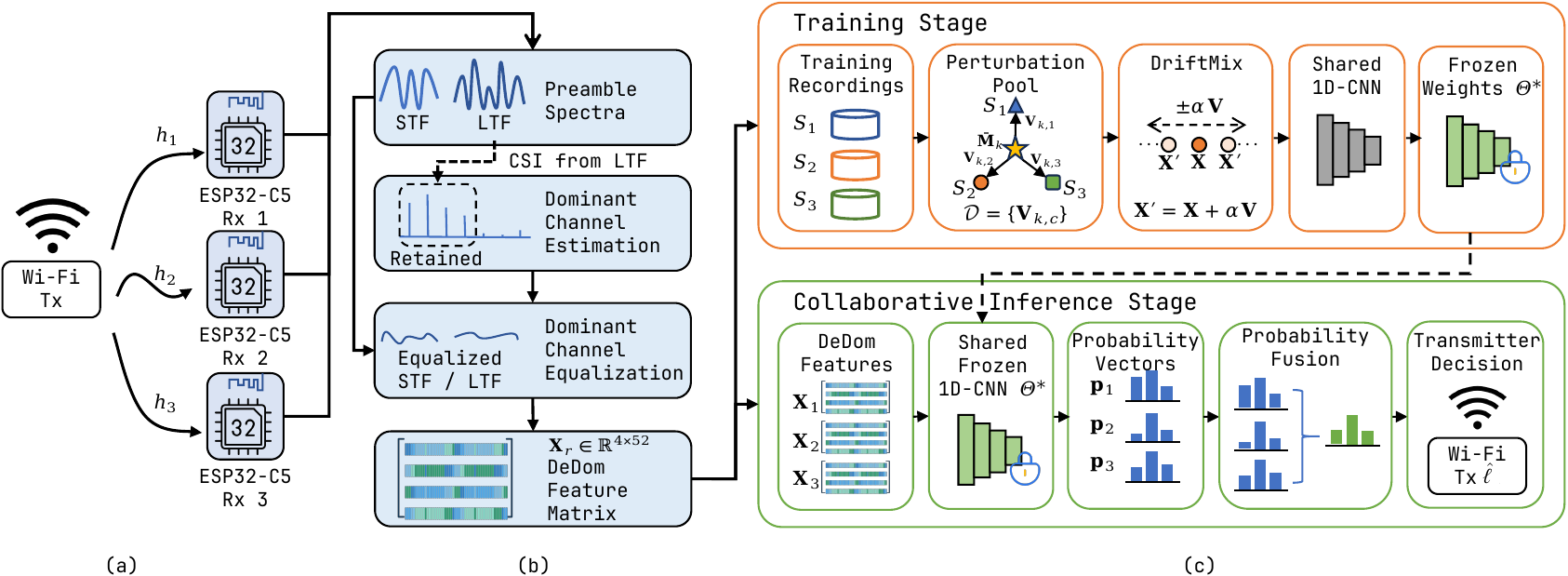}
    \caption{Overview of the proposed multi-receiver Wi-Fi RFFI framework. (a) Three ESP32-C5 receivers concurrently capture a broadcast Wi-Fi preamble. (b) \featres{} independently extracts a standardized residual feature matrix at each receiver. (c) During training, \augdmix{} perturbs pooled multi-receiver features online along empirical drift directions estimated across the training recordings to train one shared 1D-CNN; during inference, the frozen network outputs per-receiver class probabilities combined via soft fusion.}
    \label{fig:system_overview}
\end{figure*}

Figure~\ref{fig:system_overview} illustrates how the proposed framework addresses the challenges formulated in Section~\ref{sec:limitations} across $R$ spatially separated receivers, instantiated with $R=3$ in our ESP32 testbed. Spanning offline training and online inference, the framework combines three core designs at the signal, training, and system levels to suppress propagation channels, enhance temporal and cross-environment robustness, and overcome single-receiver noise and deep fading.

\textbf{\featres{} Feature Extraction.} Classifiers trained on unequalized signals readily learn location-specific channel shortcuts, whereas raw-CSI equalization strips away transmitter impairments alongside the channel. To suppress channel distortion while preventing the classifier from memorizing channel characteristics, \featres{} removes only the dominant multipath taps at each receiver and isolates a standardized residual representation that preserves fine-grained transmitter impairments across both preamble fields (Fig.~\ref{fig:system_overview}(b); Section~\ref{sec:methodology-dedom}).

\textbf{\augdmix{} Augmentation.} Even after dominant-channel equalization, residual weak multipath and varying ambient and transceiver front-end states cause features to shift across recordings, so standard supervised training over a few recordings still overfits transient training conditions. To enhance robustness against unseen channel and temporal variations, \augdmix{} operates exclusively during training to perturb features online along empirical drift directions estimated across training recordings (upper branch of Fig.~\ref{fig:system_overview}(c); Section~\ref{sec:methodology-driftmix}). These features train a compact position-preserving 1D-CNN classifier that omits frequency-axis pooling to retain subcarrier-anchored filter ripples and nonlinear STF distortions (Section~\ref{sec:classifier_arch}).

\textbf{Multi-Receiver Collaborative Inference.} Even with channel-suppressed and drift-regularized features, an individual low-cost COTS chip remains vulnerable to front-end hardware bias, elevated thermal noise, and link-specific deep multipath fades. To overcome these single-receiver bottlenecks, observations from all $R$ receivers are pooled during training to learn one shared classifier unbiased toward any single front-end. Online inference then applies soft fusion over independent per-receiver predictions to exploit spatial diversity against thermal noise and deep fades (lower branch of Fig.~\ref{fig:system_overview}(c); Section~\ref{sec:collab_rx}).
\section{Methodology}\label{sec:methodology}

This section details \featres{} feature extraction in Section~\ref{sec:methodology-dedom}, \augdmix{} augmentation in Section~\ref{sec:methodology-driftmix}, the 1D-CNN classifier backbone in Section~\ref{sec:classifier_arch}, and multi-receiver collaborative inference in Section~\ref{sec:collab_rx}.

\subsection{DeDom Feature Extraction}\label{sec:methodology-dedom}

\featres{} extracts a channel-robust residual representation independently at each receiver via dominant-channel equalization of the legacy preamble. Indoor multipath channels concentrate most of their energy within a few leading delay taps, whereas transmitter impairments such as filter ripples and nonlinear STF spectral regrowth vary finely across subcarriers and are not captured by a short tap window. \featres{} exploits this property in four steps: computing preamble spectra, estimating the dominant channel taps from the LTF, equalizing both preamble fields and removing the ideal preamble reference, and assembling the standardized feature matrix.

\subsubsection{Preamble Spectra}

Following the preamble windowing scheme in~\cite{xie2025channel2channel}, we extract four non-overlapping 64-sample windows from the preprocessed preamble $y_{k,r}[n]$ over $n \in \{0,\ldots,319\}$, as shown in Fig.~\ref{fig:preamble_structure}(a). Two STF windows each span four consecutive 16-sample short training symbols, and two LTF windows correspond to the two 64-sample long training symbols after the 32-sample guard interval:
\begin{equation}
\begin{aligned}
    \mathbf{y}_{\mathrm{STF1}} &= y_{k,r}[16:79],
    &\, \mathbf{y}_{\mathrm{STF2}} &= y_{k,r}[80:143], \\
    \mathbf{y}_{\mathrm{LTF1}} &= y_{k,r}[192:255],
    &\, \mathbf{y}_{\mathrm{LTF2}} &= y_{k,r}[256:319].
\end{aligned}
\label{eq:preamble_windows}
\end{equation}
\noindent Discarding the first and last short training symbols avoids analog filter ramp-up and symbol-boundary transients~\cite{xie2025channel2channel}. Applying a centered 64-point FFT to each window yields $Y_{\mathrm{STF1}}[m]$, $Y_{\mathrm{STF2}}[m]$, $Y_{\mathrm{LTF1}}[m]$, and $Y_{\mathrm{LTF2}}[m]$. On each occupied subcarrier $m \in \mathcal{M}_{\mathrm{occ}}$, the received spectrum satisfies
\begin{equation}
    Y_{k,r}[m] = H_{k,r}[m] T_k[m] + W_{k,r}[m],
    \label{eq:freq_obs}
\end{equation}
\noindent where $H_{k,r}[m]$ is the composite linear frequency response of the multipath channel $h_{k,r}[n]$ and the front-end of receiver $r$, $T_k[m]$ is the distorted transmitted spectrum carrying the hardware impairments of transmitter $k$, and $W_{k,r}[m]$ collects frequency-domain AWGN and residual nonlinear receiver artifacts. Since feature extraction proceeds independently per packet and receiver, we omit the subscripts $(k,r)$ hereafter.

\subsubsection{Dominant Channel Estimation}\label{sec:methodology-estimation}
Because both LTF windows carry the same known binary phase-shift keying pilot sequence $P_{\mathrm{LTF}}[m] \in \{-1, +1\}$ across all $m \in \mathcal{M}_{\mathrm{occ}}$, averaging the two LTF spectra and dividing by $P_{\mathrm{LTF}}[m]$ yields the raw least-squares CSI estimate
\begin{equation}
    \hat{H}[m] = \frac{Y_{\mathrm{LTF1}}[m] + Y_{\mathrm{LTF2}}[m]}{2 P_{\mathrm{LTF}}[m]}, \quad m \in \mathcal{M}_{\mathrm{occ}}.
    \label{eq:raw_channel_est}
\end{equation}
\begin{figure}[!t]
    \centering
    \includegraphics[width=3.4in]{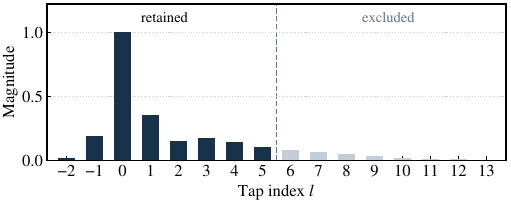}
    \caption{Channel impulse response over a 16-tap window. Dark bars indicate the retained dominant taps $l \in \mathcal{I}$.}
    \label{fig:cir16}
\end{figure}

Directly equalizing with the raw CSI $\hat{H}[m]$ in~\eqref{eq:raw_channel_est} removes subcarrier-level transmitter distortions in $T[m]$ along with $H[m]$. To separate the propagation channel from these fine-grained hardware variations, we exploit the delay-domain compactness of indoor multipath. As shown in Fig.~\ref{fig:cir16}, across a 16-tap delay window matching the IEEE 802.11a/g cyclic prefix, most multipath energy concentrates within a contiguous support of $L$ taps indexed by $l \in \mathcal{I}=\{-2,-1,\dots,L-3\}$. The two negative taps account for pulse-shaping precursors and residual symbol timing offsets. The tap count $L$ governs the trade-off between multipath suppression and fingerprint preservation; we set $L=8$, spanning 400\,ns at 20\,MHz, and evaluate its sensitivity in Section~\ref{sec:exp_dedom_ablation}. Following tap-restricted least-squares channel estimation~\cite{kong2024csirff}, we fit $\hat{H}[m]$ onto the $L$-tap support $\mathcal{I}$ so that the reconstructed response captures dominant multipath while leaving fine subcarrier-scale impairments in the equalization residual. We stack $\hat{H}[m]$ over $m \in \mathcal{M}_{\mathrm{occ}}$ into $\mathbf{c}\in\mathbb{C}^{52}$ and define the partial Fourier basis $\mathbf{B}\in\mathbb{C}^{52\times L}$ with entries $B[m,l]=e^{-j2\pi ml/64}$ for $m\in\mathcal{M}_{\mathrm{occ}}$ and $l\in\mathcal{I}$. The least-squares tap vector $\hat{\mathbf{h}} \in \mathbb{C}^{L}$ with entries $\{\hat{h}[l]\}_{l \in \mathcal{I}}$ is then obtained as
\begin{equation}
    \hat{\mathbf{h}}
    =
    (\mathbf{B}^{H}\mathbf{B})^{-1}
    \mathbf{B}^{H}\mathbf{c},
    \label{eq:cir_ls}
\end{equation}
\noindent where $(\cdot)^{H}$ denotes the conjugate transpose. Reconstructing the spectrum from $\hat{\mathbf{h}}$ gives the dominant channel estimate
\begin{equation}
    \hat{H}^{\mathrm{dom}}[m]
    =
    \sum_{l\in\mathcal{I}}
    \hat{h}[l]e^{-j2\pi ml/64},
    \quad m\in\mathcal{M}_{\mathrm{occ}}.
    \label{eq:h_dom}
\end{equation}

\subsubsection{Dominant-Channel Equalization}\label{sec:methodology-equalization}
\begin{figure}[!t]
    \centering
    \subfloat[]{\includegraphics[width=1.7in]{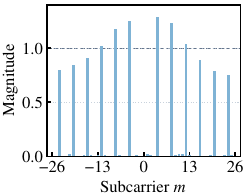}}
    \subfloat[]{\includegraphics[width=1.7in]{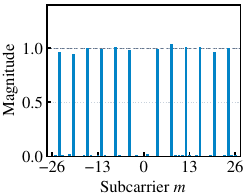}}\\[0.5ex]
    \subfloat[]{\includegraphics[width=3.4in]{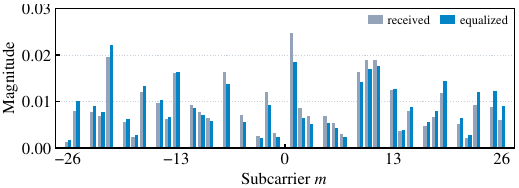}}\\[0.5ex]
    \subfloat[]{\includegraphics[width=1.7in]{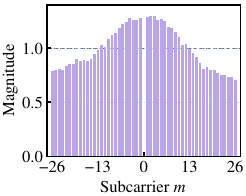}}
    \subfloat[]{\includegraphics[width=1.7in]{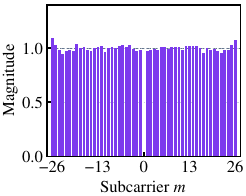}}
    \caption{Preamble spectra of a representative ESP32 packet before and after dominant-channel equalization. (a) Normalized received and (b) equalized ($|Q_{\mathrm{STF}}[m]/P_{\mathrm{STF}}[m]|$) STF active subcarriers. (c) Normalized received and equalized ($|Q_{\mathrm{STF}}[m]|$) STF null subcarriers. (d) Normalized received and (e) equalized ($|Q_{\mathrm{LTF}}[m]/P_{\mathrm{LTF}}[m]|$) LTF occupied subcarriers.}
    \label{fig:preamble_equalization}
\end{figure}

We next equalize both preamble fields using $\hat{H}^{\mathrm{dom}}[m]$. Let $\bar{Y}_{\mathrm{STF}}[m] = \frac{1}{2}(Y_{\mathrm{STF1}}[m] + Y_{\mathrm{STF2}}[m])$ and $\bar{Y}_{\mathrm{LTF}}[m] = \frac{1}{2}(Y_{\mathrm{LTF1}}[m] + Y_{\mathrm{LTF2}}[m])$ denote the window-averaged preamble spectra. For each field $\mathrm{F} \in \{\mathrm{STF}, \mathrm{LTF}\}$, regularized inverse filtering produces the equalized preamble spectrum
\begin{equation}
    Q_{\mathrm{F}}[m]
    =
    \frac{\hat{H}^{\mathrm{dom}*}[m]}
         {|\hat{H}^{\mathrm{dom}}[m]|^{2} + \lambda}
    \bar{Y}_{\mathrm{F}}[m],
    \quad m \in \mathcal{M}_{\mathrm{occ}},
    \label{eq:equalizer}
\end{equation}
\noindent where $(\cdot)^{*}$ denotes the complex conjugate. We then subtract the known ideal preamble reference to isolate the hardware residual. Let $P_{\mathrm{STF}}[m]$ denote the known STF symbol on the active subcarriers $m \in \mathcal{M}_{\mathrm{STF}}$, alongside the LTF pilot $P_{\mathrm{LTF}}[m]$ on $m \in \mathcal{M}_{\mathrm{occ}}$. On modulated subcarriers, dividing by $P_{\mathrm{F}}[m]$ and subtracting one measures the deviation from the ideal unit response. On the 40 null STF subcarriers, the nominal transmitted symbol is zero, so the equalized spectrum itself is the residual. Accordingly, the residual spectrum is defined as
\begin{equation}
    \tilde{Y}_{\mathrm{F}}[m]
    =
    \begin{cases}
        \dfrac{Q_{\mathrm{F}}[m]}{P_{\mathrm{F}}[m]} - 1,
        & \text{on modulated subcarriers}, \\[2mm]
        Q_{\mathrm{STF}}[m],
        & \text{on null STF subcarriers}.
    \end{cases}
    \label{eq:residual_spectrum}
\end{equation}
\noindent The first branch covers all 52 occupied LTF subcarriers and the 12 active STF subcarriers, while the second covers the 40 null STF subcarriers in $\mathcal{M}_{\mathrm{occ}}\setminus\mathcal{M}_{\mathrm{STF}}$. When $\lambda = 0$, the modulated-subcarrier residual admits the equivalent form
\[
    \begin{aligned}
        \bar{Y}_{\mathrm{F}}^{\mathrm{ideal}}[m]
        &= \hat{H}^{\mathrm{dom}}[m]P_{\mathrm{F}}[m], \\
        \tilde{Y}_{\mathrm{F}}[m]
        &=
        \frac{\bar{Y}_{\mathrm{F}}[m] - \bar{Y}_{\mathrm{F}}^{\mathrm{ideal}}[m]}
             {\bar{Y}_{\mathrm{F}}^{\mathrm{ideal}}[m]},
    \end{aligned}
\]
which explicitly measures the relative deviation of the received spectrum from an ideal preamble propagated through the estimated dominant channel. Introducing a small regularization constant $\lambda > 0$ prevents noise amplification on deeply faded subcarriers. We fix $\lambda$ to the median noise-to-signal ratio of the training set, with per-packet noise variance estimated from the difference between $Y_{\mathrm{LTF1}}[m]$ and $Y_{\mathrm{LTF2}}[m]$.

Figure~\ref{fig:preamble_equalization} illustrates the regularized inverse filtering in~\eqref{eq:equalizer} prior to the reference subtraction in~\eqref{eq:residual_spectrum}. Dominant-channel equalization removes the frequency-selective fading slope across the 12 active STF subcarriers in Figs.~\ref{fig:preamble_equalization}(a) and~\ref{fig:preamble_equalization}(b) and flattens the multipath envelope across the 52 occupied LTF subcarriers in Figs.~\ref{fig:preamble_equalization}(d) and~\ref{fig:preamble_equalization}(e). The received panels plot $|\bar{Y}_{\mathrm{F}}[m]/P_{\mathrm{F}}[m]|$ normalized by its mean active-subcarrier magnitude, and the equalized modulated-subcarrier panels plot $|Q_{\mathrm{F}}[m]/P_{\mathrm{F}}[m]|$. The null-subcarrier panel compares the normalized $|\bar{Y}_{\mathrm{STF}}[m]|$ with $|Q_{\mathrm{STF}}[m]|$. After subtracting the unit reference on modulated subcarriers, the resulting residuals retain fine subcarrier ripples from transmitter filter and I/Q impairments in the LTF, alongside PA-induced in-band spectral regrowth on the 40 null STF subcarriers in Fig.~\ref{fig:preamble_equalization}(c)~\cite{xie2025spectral}.

\subsubsection{Feature Matrix}
Stacking the real and imaginary parts of the residual vectors $\tilde{\mathbf{y}}_{\mathrm{STF}}, \tilde{\mathbf{y}}_{\mathrm{LTF}} \in \mathbb{C}^{52}$ across $m \in \mathcal{M}_{\mathrm{occ}}$ forms the unnormalized \featres{} matrix
\begin{equation}
    \mathbf{X}_{\mathrm{raw}}
    =
    \begin{bmatrix}
        \Re(\tilde{\mathbf{y}}_{\mathrm{STF}}) \\
        \Re(\tilde{\mathbf{y}}_{\mathrm{LTF}}) \\
        \Im(\tilde{\mathbf{y}}_{\mathrm{STF}}) \\
        \Im(\tilde{\mathbf{y}}_{\mathrm{LTF}})
    \end{bmatrix}
    \in \mathbb{R}^{4 \times 52}.
    \label{eq:res_feature}
\end{equation}
\noindent Because active and null STF subcarriers differ substantially in magnitude, we standardize $\mathbf{X}_{\mathrm{raw}}$ element-wise with the training-set mean $\boldsymbol{\mu}_{\mathrm{train}} \in \mathbb{R}^{4 \times 52}$ and standard deviation $\boldsymbol{\sigma}_{\mathrm{train}} \in \mathbb{R}^{4 \times 52}$. This yields $\mathbf{X} \in \mathbb{R}^{4 \times 52}$ as the standardized \featres{} feature representation.

\subsection{DriftMix Augmentation}\label{sec:methodology-driftmix}

\begin{figure}[!t]
    \centering
    \includegraphics[width=3.44in]{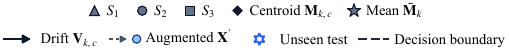}\\[0.5ex]
    \subfloat[]{\includegraphics[width=1.68in]{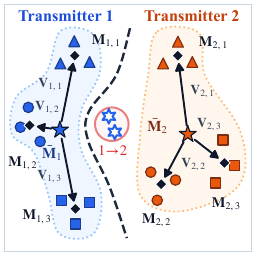}}\hspace{0.08in}%
    \subfloat[]{\includegraphics[width=1.68in]{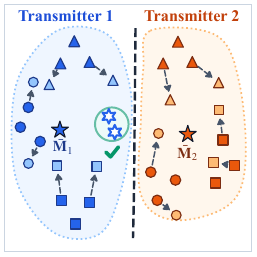}}
    \caption{Overview of empirical drift estimation and \augdmix{} augmentation. (a) Empirical drift matrices $\mathbf{V}_{k,c} = \mathbf{M}_{k,c} - \bar{\mathbf{M}}_k$ and \stdce{} classification failure ($1 \!\to\! 2$) on unseen test packets. (b) Online augmentation with randomly scaled drift matrices sampled from the shared perturbation pool and the resulting regularized class decision boundary.}
    \label{fig:driftmix_overview}
\end{figure}

Although \featres{} removes the dominant multipath profile within each packet, standardized features of the same transmitter still exhibit temporal drift across recordings collected at different times. We attribute this post-equalization drift to two coupled sources: weaker multipath components outside the retained tap window $\mathcal{I}$ that vary with ambient reflections and link conditions, and slowly varying transceiver front-end states across recordings~\cite{saeif2023day,yu2026multiphysics}. Training directly on a few recordings under \stdce{} leaves the classifier vulnerable to shifts beyond the observed training states. As illustrated in Fig.~\ref{fig:driftmix_overview}(a), both temporal drift and residual multipath in unseen scenarios perturb standardized features along similar post-equalization directions and can push test samples across decision boundaries.

To capture these drift directions from the training set, let $\mathcal{S}_{k,c}$ denote the set of standardized feature matrices $\mathbf{X} \in \mathbb{R}^{4 \times 52}$ from transmitter $k \in \{1,\dots,K\}$ in training recording $c \in \{1,\dots,C\}$, pooled across all $R$ receivers. For each transmitter $k$, we compute its per-recording centroid $\mathbf{M}_{k,c}$ and recording-averaged centroid $\bar{\mathbf{M}}_k$ as
\begin{equation}
    \mathbf{M}_{k,c} = \frac{1}{|\mathcal{S}_{k,c}|} \sum_{\mathbf{X} \in \mathcal{S}_{k,c}} \mathbf{X},
    \quad
    \bar{\mathbf{M}}_k = \frac{1}{C} \sum_{c=1}^C \mathbf{M}_{k,c}.
    \label{eq:centroids}
\end{equation}
\noindent The empirical drift matrix of transmitter $k$ in recording $c$ is then obtained by centering $\mathbf{M}_{k,c}$ with respect to $\bar{\mathbf{M}}_k$:
\begin{equation}
    \mathbf{V}_{k,c} = \mathbf{M}_{k,c} - \bar{\mathbf{M}}_k.
    \label{eq:drift_vector}
\end{equation}
\noindent Averaging over $\mathcal{S}_{k,c}$ suppresses per-packet thermal noise so $\mathbf{M}_{k,c}$ estimates the per-recording feature mean, while subtracting $\bar{\mathbf{M}}_k$ removes the static signature of transmitter $k$ and isolates a zero-mean temporal feature shift $\mathbf{V}_{k,c}$.

Across $C$ training recordings, an individual transmitter provides $C-1$ independent drift directions. Because all $K$ legitimate transmitters propagate through the same indoor environment and receiver front-ends at the training location, pooling their centered shifts $\{\mathbf{V}_{k,c}\}$ expands the available drift directions $K$-fold without additional recording overhead, capturing diverse realizations of post-equalization temporal drift. Each drift matrix is centered and thus carries no static device signature. Adding a drift matrix estimated from one transmitter to a sample of another therefore perturbs the sample around its own class mean along a realistic drift direction, rather than systematically shifting it toward another device class. Accordingly, we gather $\{\mathbf{V}_{k,c}\}$ across all $K$ transmitters and $C$ recordings into a shared perturbation pool
\begin{equation}
    \mathcal{D} = \{ \mathbf{V}_{k,c} \mid k \in \{1,\dots,K\},\, c \in \{1,\dots,C\} \}.
    \label{eq:drift_dictionary}
\end{equation}
\noindent As shown in Fig.~\ref{fig:driftmix_overview}(b), \augdmix{} performs online augmentation on mini-batches during training: at each training step, every standardized feature $\mathbf{X}$ is perturbed on the fly while preserving its ground-truth device label via
\begin{equation}
    \mathbf{X}' = \mathbf{X} + \alpha \mathbf{V},
    \quad
    \mathbf{V} \sim \mathcal{U}(\mathcal{D}),
    \quad
    \alpha \sim \mathcal{N}(0, \sigma^2),
    \label{eq:driftmix_perturb}
\end{equation}
\noindent where $\sigma = 1.0$ controls the perturbation scale. Generating fresh scaled perturbations online across training epochs exposes the classifier to a continuous range of empirical drift realizations without increasing dataset storage, encouraging invariance along realistic drift directions rather than memorization of the $C$ training recordings.

\subsection{1D-CNN Classifier Backbone}\label{sec:classifier_arch}

\begin{table}[!t]
\caption{Architecture of the 1D-CNN Classifier Backbone}
\label{tab:network_arch}
\centering
\footnotesize
\setlength{\tabcolsep}{0pt}
\renewcommand{\arraystretch}{1.12}
\begin{tabular*}{\columnwidth}{@{\extracolsep{\fill}}lllll@{}}
\toprule
\textbf{Stage} & \textbf{Component} & \textbf{Kernel / Stride} & \textbf{Norm. / Act.} & \textbf{Output} \\
\midrule
Input & Feature matrix $\mathbf{X}$ & --- & --- & $4 \times 52$ \\
Block 1 & Conv1D & 5 / 1 & BN, ReLU & $64 \times 52$ \\
Block 2 & Conv1D & 5 / 1 & BN, ReLU & $64 \times 52$ \\
\midrule
\multirow{2}{*}{Head}
& Flatten + Dropout & rate $0.3$ & --- & $3328$ \\
& Linear & $3328 \to 256$ & BN, ReLU & $256$ \\
\midrule
Classifier & Linear & $256 \to K$ & --- & $K$ \\
\bottomrule
\end{tabular*}
\end{table}

To classify the standardized or \augdmix{}-perturbed feature matrices, $f_\Theta(\cdot)$ adopts the compact position-preserving 1D-CNN architecture detailed in Table~\ref{tab:network_arch}. Because front-end filter ripples and the interleaved active and null STF subcarriers are tied to specific subcarrier indices, strided downsampling or global average pooling along the subcarrier axis would discard position-dependent hardware cues. The feature extractor therefore applies two unit-stride 1D convolutional blocks, each with kernel size 5, batch normalization (BN), and ReLU activation, along the 52-subcarrier dimension to capture local inter-subcarrier correlations while preserving full spectral resolution. The resulting $64 \times 52$ feature map is flattened directly without pooling, regularized with dropout at a rate of $0.3$, projected through a 256-neuron dense layer with BN and ReLU, and fed into a $K$-way linear classification layer.

\subsection{Multi-Receiver Collaborative Inference}\label{sec:collab_rx}

Even with dominant-channel equalization and drift-augmented training, an individual low-cost COTS receiver remains constrained by front-end bias and elevated thermal noise. Thanks to the broadcast nature of Wi-Fi transmissions, a frame emitted by a DUT can be captured concurrently by $R$ spatially separated receivers~\cite{shen2024towards}. Spatial separation provides diverse small-scale fading realizations across links, while pooling \featres{} residuals from multiple receivers during training discourages the shared classifier $f_\Theta(\cdot)$ from overfitting any single receiver's front-end characteristics. In the inference stage, the framework independently extracts the standardized \featres{} matrix $\mathbf{X}_r \in \mathbb{R}^{4 \times 52}$ for each receiver $r \in \{1,\dots,R\}$ and evaluates the trained shared network $f_{\Theta^*}(\cdot)$ to obtain a softmax probability vector $\mathbf{p}_r = \mathrm{Softmax}(f_{\Theta^*}(\mathbf{X}_r)) \in \mathbb{R}^{K}$. The system then combines these independent inferences via soft fusion~\cite{shen2024towards}:
\begin{equation}
    \bar{\mathbf{p}} = \frac{1}{R} \sum_{r=1}^{R} \mathbf{p}_r,
    \quad
    \hat{\ell} = \arg\max_{k \in \{1,\dots,K\}} \bar{p}_k.
    \label{eq:array_fusion}
\end{equation}
\noindent Soft fusion over class probability vectors allows scaling the receiver count $R$ without changing the network architecture or parameter count, suppressing isolated deep fades, low-SNR errors, and receiver-specific artifacts.

\section{Experimental Evaluation}\label{sec:exp_eval}

\subsection{Testbed Setup}\label{sec:exp_testbed}

\begin{figure}[!t]
    \centering
    \subfloat[]{\includegraphics[width=1.65in]{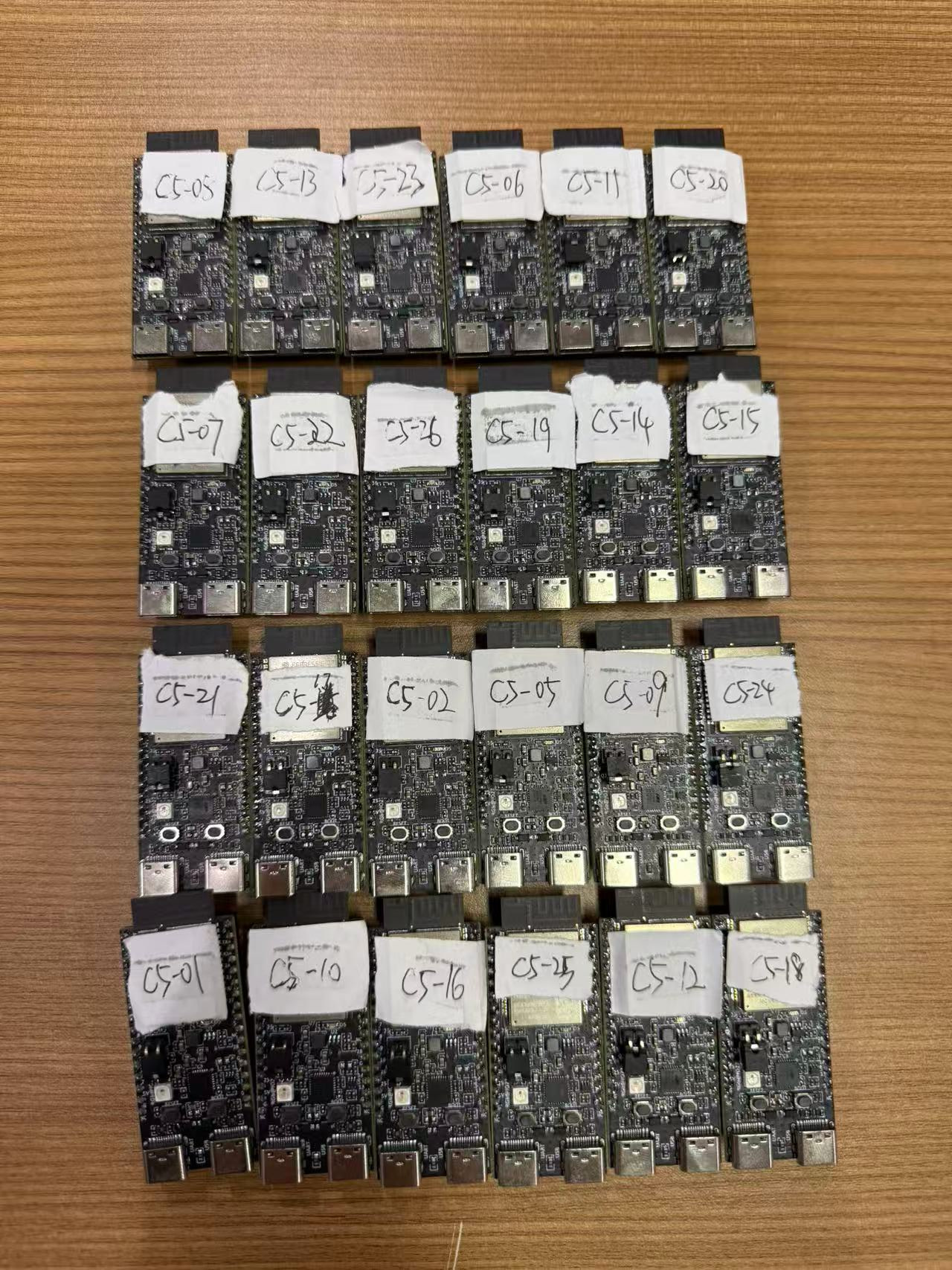}}\hspace{0.15in}%
    \subfloat[]{\includegraphics[width=1.65in]{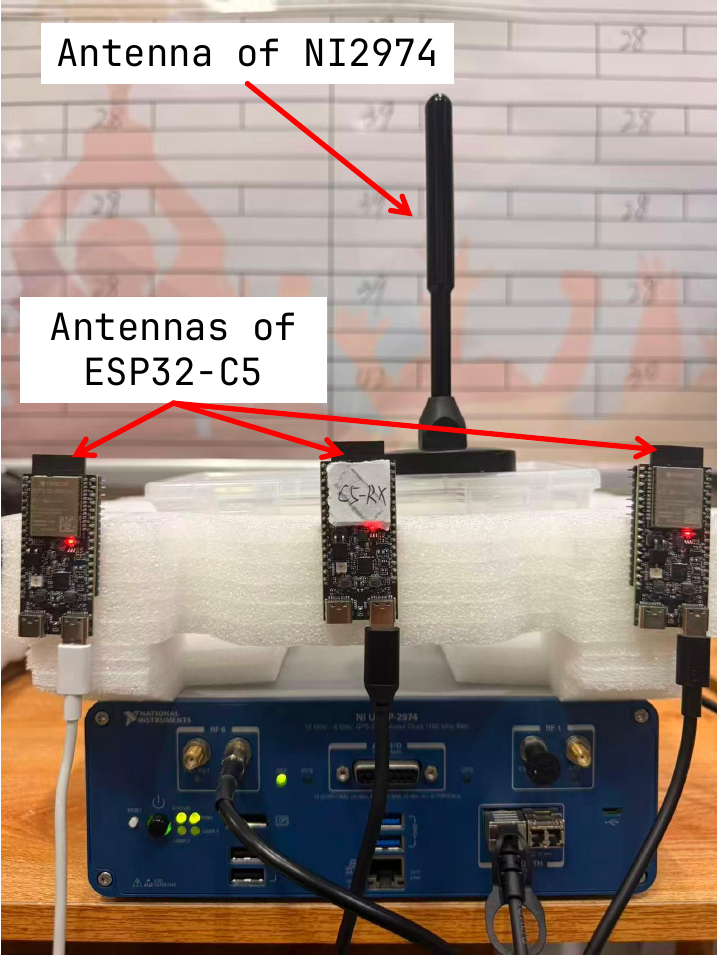}}
    \caption{Experimental testbed deployment. (a) 24 commercial ESP32-C5 DUTs. (b) Three closely spaced ESP32-C5 receivers placed alongside the external antenna of the reference NI USRP-2974 SDR.}
    \label{fig:txrx}
\end{figure}

\subsubsection{ESP32 as a Low-Cost SDR}\label{sec:system_implementation}

Each low-cost receiver is a COTS Espressif ESP32-C5 single-chip Wi-Fi transceiver~\cite{esp32c5} with an on-board printed circuit board (PCB) antenna, priced at about US\$10. Extending the open-source ESP-SDR firmware~\cite{espsdr}, we configure each chip to capture raw 20\,MHz, 10-bit baseband I/Q snapshots of the legacy STF and LTF.

To transfer these snapshots reliably, the firmware employs frame-triggered buffering. Continuous 20\,MHz sampling at 10-bit I/Q resolution generates a 400\,Mb/s stream that far exceeds the chip's 12\,Mb/s USB Full-Speed interface. Instead of streaming analog-to-digital converter samples continuously to the host, each chip buffers short sample bursts in internal static random-access memory and uses the on-chip Wi-Fi hardware to gate snapshot transfers. A snapshot is forwarded over USB once a valid IEEE 802.11 frame is confirmed, discarding idle-channel noise and unrelated traffic on chip.

\subsubsection{Multi-Receiver ESP32 Implementation}

Following the collaborative protocol in Section~\ref{sec:collab_rx}, we mount $R=3$ ESP32-C5 receivers on a linear bracket at a half-wavelength spacing of 6\,cm for a total hardware cost of US\$30, as shown in Fig.~\ref{fig:txrx}(b). Each board forwards its captured preamble snapshots over USB to a host computer, which independently extracts \featres{} features, evaluates the shared 1D-CNN for each receiver, and combines their predictions via soft fusion.

To benchmark this low-cost implementation against laboratory-grade equipment, we co-locate a US\$30,000 NI USRP-2974 reference SDR~\cite{usrp2974} next to the three ESP32 receivers, as shown in Fig.~\ref{fig:txrx}(b). Its internal oven-controlled crystal oscillator provides a 25\,ppb frequency stability, bounding receiver-side CFO drift within about $\pm 62$\,Hz at 2462\,MHz.

\subsubsection{Transmitters}

We employ $K = 24$ commercial ESP32-C5 boards as the DUTs, all of the same model as the receivers and equipped with identical on-board PCB antennas, as shown in Fig.~\ref{fig:txrx}(a). Operating on 2.4\,GHz Wi-Fi Channel 11 at $f_c = 2462$\,MHz with a 20\,MHz bandwidth, the DUTs take turns broadcasting IEEE 802.11g frames carrying the legacy preamble under a time-division schedule. Only one DUT transmits at any instant while all four receivers capture the over-the-air waveforms concurrently. Each DUT is assigned a 5-minute transmission slot in every training recording, so that each training recording lasts approximately two hours, and a 2-minute slot in every test recording.
\begin{figure}[!t]
    \centering
    \includegraphics[width=3in]{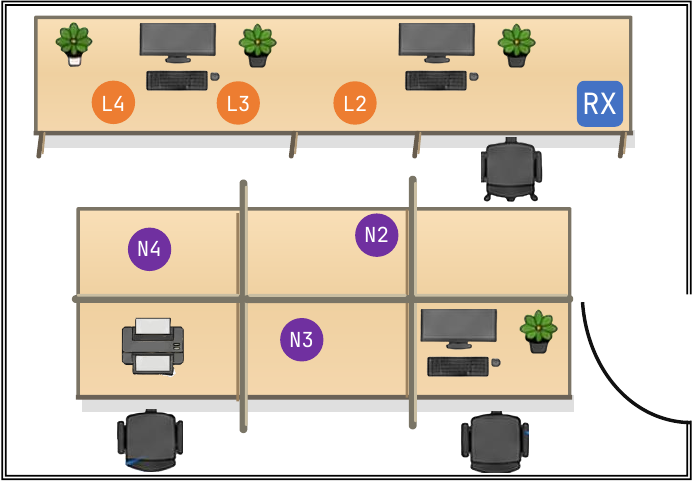}
    \caption{Indoor floor plan and measurement layout. Training recordings $S_1$--$S_3$ are collected at different times at the 2\,m LoS position L2, whereas evaluation spans L2 and five unseen LoS and NLoS positions L3, L4, N2, N3, and N4.}
    \label{fig:room}
\end{figure}

\subsection{Dataset and Training Protocol}\label{sec:exp_setup}

\subsubsection{Scenarios and Dataset}

\begin{table}[!t]
\caption{Dataset Statistics and Receive SNRs Across Scenarios}
\label{tab:dataset_stats}
\centering
\footnotesize
\setlength{\tabcolsep}{0pt}
\renewcommand{\arraystretch}{1.12}
\begin{tabular*}{\columnwidth}{@{\extracolsep{\fill}}lcccccc@{}}
\toprule
\textbf{Metric} & \textbf{L2} & \textbf{L3} & \textbf{L4} & \textbf{N2} & \textbf{N3} & \textbf{N4} \\
\midrule
ESP32 Mean SNR (dB) & 35.34 & 35.98 & 33.26 & 32.22 & 32.64 & 31.53 \\
NI Mean SNR (dB) & 40.80 & 39.87 & 40.54 & 38.89 & 40.79 & 40.68 \\
Test Packets     & 2,121 & 2,472 & 2,089 & 2,186 & 2,232 & 2,327 \\
\bottomrule
\end{tabular*}
\end{table}

As shown in Fig.~\ref{fig:room}, data collection spans six indoor DUT positions relative to the receivers: three LoS positions L2, L3, and L4 at distances of 2\,m, 3\,m, and 4\,m, and three obstructed NLoS positions N2, N3, and N4 at matching distances across partitioned desks. All training packets are collected exclusively at the 2\,m LoS position L2 across $C=3$ separate recordings $S_1$, $S_2$, and $S_3$ taken at different times on the same day. This design supports two evaluation protocols that examine cross-environment generalization and multi-day temporal stability separately:
\begin{itemize}
    \item \textbf{Same-Position and Cross-Environment Generalization.} Classifiers trained solely on $S_1$--$S_3$ at L2 are evaluated across all six positions in Fig.~\ref{fig:room}. A later held-out recording at L2 assesses same-position generalization across recordings, whereas L3--L4 and N2--N4 evaluate generalization to unseen distances and NLoS obstruction.
    \item \textbf{Cross-Day Temporal Stability.} Additional test recordings collected at L2 on four separate days at separations of 1, 5, 8, and 9 days from training evaluate cross-day stability at a fixed location without retraining.
\end{itemize}

\begin{table*}[!t]
\caption{Identification Accuracy (\%) Across Six Indoor Propagation Scenarios}
\label{tab:cross_env_features}
\centering
\footnotesize
\setlength{\tabcolsep}{5pt}
\renewcommand{\arraystretch}{1.12}
\begin{tabular}{llcccccc}
\toprule
\multirow{2}{*}{\textbf{Feature Representation}} & \multirow{2}{*}{\textbf{Training Scheme}} & \multicolumn{3}{c}{\textbf{LoS}} & \multicolumn{3}{c}{\textbf{NLoS}} \\
\cmidrule(lr){3-5} \cmidrule(lr){6-8}
& & \textbf{L2} & \textbf{L3} & \textbf{L4} & \textbf{N2} & \textbf{N3} & \textbf{N4} \\
\midrule
\multirow{2}{*}{\featraw{}~\cite{sankhe2019no}} 
& \stdce{}  & $64.71 \pm 1.92$ & $36.25 \pm 1.29$ & $26.15 \pm 1.17$ & $36.49 \pm 0.98$ & $32.18 \pm 2.27$ & $21.44 \pm 1.24$ \\
& \augdmix{} & $90.78 \pm 0.82$ & $58.88 \pm 0.71$ & $47.40 \pm 0.78$ & $56.38 \pm 0.52$ & $48.83 \pm 1.14$ & $41.45 \pm 1.23$ \\
\midrule
\multirow{2}{*}{\featfft{}~\cite{al2020exposing,zeng2023multi}} 
& \stdce{}  & $78.39 \pm 0.77$ & $51.35 \pm 0.92$ & $32.25 \pm 1.04$ & $52.72 \pm 0.93$ & $41.18 \pm 1.07$ & $29.69 \pm 0.48$ \\
& \augdmix{} & $92.26 \pm 0.60$ & $66.33 \pm 0.60$ & $52.00 \pm 0.98$ & $61.80 \pm 0.85$ & $52.04 \pm 0.77$ & $44.36 \pm 1.13$ \\
\midrule
\multirow{2}{*}{\featlogspec{}~\cite{xie2025channel2channel}} 
& \stdce{}  & $59.30 \pm 1.40$ & $39.38 \pm 1.33$ & $22.94 \pm 1.42$ & $34.08 \pm 1.49$ & $25.32 \pm 1.14$ & $17.85 \pm 1.26$ \\
& \augdmix{} & $85.87 \pm 0.37$ & $68.67 \pm 0.56$ & $47.21 \pm 1.16$ & $49.48 \pm 0.64$ & $44.44 \pm 0.48$ & $36.96 \pm 0.40$ \\
\midrule
\multirow{2}{*}{\featmicro{}~\cite{kong2024csirff}} 
& \stdce{}  & $92.07 \pm 0.56$ & $72.85 \pm 0.43$ & $48.14 \pm 0.32$ & $63.29 \pm 0.58$ & $54.62 \pm 0.53$ & $42.51 \pm 0.60$ \\
& \augdmix{} & $95.09 \pm 0.09$ & $82.19 \pm 0.65$ & $55.86 \pm 0.37$ & $67.30 \pm 0.74$ & $61.25 \pm 0.49$ & $47.56 \pm 0.48$ \\
\midrule
\multirow{2}{*}{CLPS~\cite{tang2024causal}} 
& \stdce{}  & $61.61 \pm 0.51$ & $41.00 \pm 0.46$ & $22.94 \pm 0.97$ & $38.44 \pm 1.06$ & $30.86 \pm 1.44$ & $19.59 \pm 1.45$ \\
& \augdmix{} & $90.66 \pm 0.13$ & $68.62 \pm 0.72$ & $49.89 \pm 1.17$ & $64.36 \pm 0.27$ & $47.70 \pm 0.72$ & $43.02 \pm 0.93$ \\
\midrule
\multirow{2}{*}{\textbf{\featres{}}}
& \stdce{}  & \underline{$98.56 \pm 0.26$} & \underline{$84.21 \pm 0.44$} & \underline{$64.45 \pm 0.40$} & \underline{$78.44 \pm 0.38$} & \underline{$71.85 \pm 0.62$} & \underline{$60.95 \pm 0.44$} \\
& \augdmix{} & $\mathbf{99.34 \pm 0.15}$ & $\mathbf{89.99 \pm 0.15}$ & $\mathbf{72.75 \pm 0.83}$ & $\mathbf{82.83 \pm 0.24}$ & $\mathbf{75.88 \pm 0.47}$ & $\mathbf{66.07 \pm 0.40}$ \\
\bottomrule
\end{tabular}
\end{table*}

Table~\ref{tab:dataset_stats} summarizes the number of test packets concurrently captured by all four receivers alongside the mean receive SNRs across the six scenarios. The ESP32 receivers operate at mean SNRs of 33.26--35.98\,dB in LoS and 31.53--32.64\,dB in NLoS, whereas the low-noise NI USRP-2974 front-end maintains roughly 40\,dB across all scenarios, corresponding to a 3.9 to 9.2\,dB SNR advantage over the COTS chips.

\subsubsection{Training Protocol and Metrics}

All neural networks are implemented in PyTorch and trained on an NVIDIA RTX 3070 GPU using AdamW with mini-batch size 256, initial learning rate $3 \times 10^{-4}$ decayed via cosine annealing over 120 epochs, and weight decay $10^{-2}$. For a fair cross-platform comparison, both the three-receiver ESP32 system and the single-antenna NI USRP-2974 are trained on the same number of training samples, i.e., 9,864 preamble waveforms per platform, subsampled from recordings $S_1$--$S_3$ to 137 waveforms per DUT per recording. The ESP32 system draws these in equal shares from its three receivers, i.e., 3,288 per receiver, whereas all 9,864 come from the single NI USRP-2974. Trained classifiers are evaluated across all test scenarios without target-domain fine-tuning. Unless otherwise stated, results use \featres{}, \augdmix{}, and collaborative soft fusion across $R=3$ ESP32 receivers.

Identification accuracy is defined as the percentage of test packets assigned to the true transmitter, and accuracy differences are reported in percentage points using the \% symbol. All tables and figures report the mean and standard deviation across five independent training runs. Within each table column, the best and second-best results are highlighted in \textbf{bold} and \underline{underline} font, respectively.

\subsection{Effect of the DeDom Representation}\label{sec:exp_ablation}

\subsubsection{Comparison with Existing Representations}\label{sec:exp_cross_env}

To isolate the impact of the signal representation from classifier architecture, we compare \featres{} against five baseline representations using the same 1D-CNN backbone in Section~\ref{sec:classifier_arch}, adjusting only the input dimensions. Three unequalized baselines extract time-domain preamble I/Q samples, denoted \featraw{}~\cite{sankhe2019no}, preamble Fourier spectra, denoted \featfft{}~\cite{al2020exposing,zeng2023multi}, and preamble log-power spectra, denoted \featlogspec{}~\cite{xie2025channel2channel}. Two channel-robust baselines compute centralized log-power spectra (CLPS)~\cite{tang2024causal} and 17-tap LTF delay-domain projection residuals, denoted \featmicro{}~\cite{kong2024csirff}. Each representation is evaluated under both \stdce{} and \augdmix{}, with \augdmix{} drift matrices estimated in its standardized feature space.

As shown in Table~\ref{tab:cross_env_features}, \featres{} combined with \augdmix{} achieves the highest accuracy across all six scenarios, reaching 99.34\% at the training position L2 and 81.14\% on average across all scenarios. Three key observations emerge:
\begin{enumerate}
    \item \textbf{Vulnerability of Baseline Representations.} Unequalized representations, namely \featraw{}, \featfft{}, and \featlogspec{}, degrade severely at unseen distances and under NLoS obstruction by overfitting the training-location channel. Under \stdce{}, \featraw{} drops from 64.71\% at L2 to 21.44\% at N4. CLPS normalizes per-packet spectral power but discards phase information, reaching only 19.59\% at N4 under \stdce{}. Although \featmicro{} suppresses multipath via LTF delay-domain projection to achieve 92.07\% at L2, omitting the STF caps N4 accuracy at 42.51\% under \stdce{}.
    
    \item \textbf{Signal-Level Advantage of \featres{}.} Even under \stdce{} without augmentation, \featres{} attains 98.56\% at L2 and 60.95\% at N4, surpassing every baseline in all six scenarios, including baselines trained with \augdmix{}. Equalizing both preamble fields with the 8-tap dominant channel thus separates indoor multipath from complex-valued transmitter impairments more effectively than magnitude-only or LTF-only designs.
    
    \item \textbf{Consistent Gains from \augdmix{}.} \augdmix{} consistently improves accuracy over \stdce{} across all six representations and all six scenarios. Paired with \featres{}, it boosts accuracy by 8.30\% from 64.45\% to 72.75\% at L4 and by 5.12\% from 60.95\% to 66.07\% at N4, outperforming the strongest augmented baseline \featmicro{} at 47.56\% by 18.51\% at N4.
\end{enumerate}

Together, \featres{} and \augdmix{} yield complementary signal- and training-level gains across all scenarios.

\subsubsection{Ablation of Preamble Fields and Retained Taps}\label{sec:exp_dedom_ablation}

We next ablate the two core design choices of \featres{}: joint STF-LTF inclusion and the retained tap count $L$. First, fixing $L=8$, we compare \featres{} against STF-only and LTF-only residuals. Second, retaining both fields, we evaluate $L=4$ spanning 200\,ns, the default $L=8$ spanning 400\,ns, and $L=16$ spanning the 800\,ns cyclic prefix, all starting at $l=-2$, alongside direct equalization with the raw CSI $\hat{H}[m]$.

\begin{table}[!t]
\caption{Ablation of Preamble Fields and Retained Taps}
\label{tab:preamble_ablation}
\centering
\footnotesize
\setlength{\tabcolsep}{0pt}
\renewcommand{\arraystretch}{1.12}
\medmuskip=1.5mu
\begin{tabular*}{\columnwidth}{@{\extracolsep{\fill}}lcccc@{}}
\toprule
\multirow{2}{*}{\textbf{Configuration}} & \multicolumn{2}{c}{\textbf{\stdce{}}} & \multicolumn{2}{c}{\textbf{\augdmix{}}} \\
\cmidrule(lr){2-3} \cmidrule(lr){4-5}
& \textbf{LoS Mean} & \textbf{NLoS Mean} & \textbf{LoS Mean} & \textbf{NLoS Mean} \\
\midrule
\multicolumn{5}{@{}l@{}}{\textbf{Preamble-Field Configuration}} \\
STF Only & $45.21 \pm 0.57$ & $29.63 \pm 0.41$ & $47.90 \pm 0.40$ & $30.66 \pm 0.30$ \\
LTF Only & $77.62 \pm 0.21$ & $61.85 \pm 0.31$ & $83.84 \pm 0.15$ & $67.85 \pm 0.53$ \\
\midrule
\multicolumn{5}{@{}l@{}}{\textbf{Number of Retained Taps}} \\
Raw CSI & $39.22 \pm 0.70$ & $24.12 \pm 0.26$ & $46.43 \pm 0.17$ & $27.70 \pm 0.41$ \\
$L=4$ & $72.83 \pm 0.66$ & $53.76 \pm 0.58$ & $80.98 \pm 0.25$ & $63.78 \pm 0.46$ \\
$L=16$ & \underline{$79.13 \pm 0.38$} & \underline{$64.99 \pm 0.39$} & \underline{$84.53 \pm 0.35$} & \underline{$69.57 \pm 0.28$} \\
\textbf{$\boldsymbol{L=8}$, \featres{}} & $\mathbf{82.41 \pm 0.17}$ & $\mathbf{70.41 \pm 0.18}$ & $\mathbf{87.36 \pm 0.31}$ & $\mathbf{74.92 \pm 0.27}$ \\
\bottomrule
\end{tabular*}
\end{table}

Table~\ref{tab:preamble_ablation} leads to three conclusions:
\begin{itemize}
    \item \textbf{Complementarity of STF and LTF.} Removing the STF lowers mean NLoS accuracy from 74.92\% to 67.85\% under \augdmix{} and from 70.41\% to 61.85\% under \stdce{}. Whereas the equalized LTF captures hardware residuals across all 52 occupied subcarriers, the equalized STF provides complementary cues across its active and null subcarriers, including PA-induced nonlinear spectral regrowth~\cite{xie2025spectral}.
    \item \textbf{Failure of Raw-CSI Equalization.} Equalizing directly with the raw CSI $\hat{H}[m]$ reduces accuracy to 46.43\% in LoS and 27.70\% in NLoS under \augdmix{}. Because $\hat{H}[m]$ is estimated directly from the LTF without delay truncation, dividing by $\hat{H}[m]$ eliminates LTF hardware residuals and cancels shared transmitter impairments on active STF subcarriers.
    \item \textbf{Effect of Retained Tap Count.} Consistent with the indoor delay profile in Fig.~\ref{fig:cir16}, the default $L=8$ window captures dominant multipath energy and achieves the highest NLoS accuracy of 74.92\% under \augdmix{}. Narrowing the support to $L=4$ leaves delayed reflections uncompensated and drops NLoS accuracy by 11.14\% to 63.78\%. Expanding it to $L=16$ lowers NLoS accuracy by 5.35\% to 69.57\%, likely because the over-parameterized channel estimate absorbs fine transmitter filter ripples. Thus, $L=8$ provides the best trade-off between multipath suppression and fingerprint preservation.
\end{itemize}

\subsection{Effect of the DriftMix Training Scheme}\label{sec:exp_training_methods}

We next examine whether the gains of \augdmix{} stem specifically from empirical drift directions rather than generic noise perturbation or receiver-invariance regularization. Fixing \featres{}, the 1D-CNN backbone, and the three ESP32 receivers, we compare \augdmix{} against \stdce{}, two perturbation baselines, and three domain-invariant training methods. The two perturbation baselines are Isotropic Gaussian, which replaces each empirical drift matrix $\mathbf{V}_{k,c}$ with a Frobenius-norm-matched isotropic Gaussian matrix $\mathbf{V}_{\mathrm{rand}} \in \mathbb{R}^{4 \times 52}$, and Synthetic Multipath, which passes training preambles through simulated Rayleigh fading channels before feature extraction. Using the training receiver labels on the same classifier backbone, we also evaluate Adversarial gradient reversal layer (GRL)~\cite{shen2024towards} with a receiver discriminator, Receiver-Independent Emitter Identification (RIEI)~\cite{zhang2025domain} with orthogonal transmitter and receiver subspaces, and Feature Recombination~\cite{zhou2025disentangled} with latent feature masking and cross-sample feature reconstruction.

\begin{table}[!t]
\caption{Comparison of Training Schemes Using the Three-Receiver ESP32 Implementation and the \featres{} Representation}
\label{tab:training_schemes}
\centering
\footnotesize
\setlength{\tabcolsep}{0pt}
\renewcommand{\arraystretch}{1.12}
\begin{tabular*}{\columnwidth}{@{\extracolsep{\fill}}lcc@{}}
\toprule
\textbf{Training Scheme} & \textbf{LoS Mean} & \textbf{NLoS Mean} \\
\midrule
\stdce{} & \underline{$82.41 \pm 0.17$} & \underline{$70.41 \pm 0.18$} \\
Isotropic Gaussian & $79.81 \pm 0.34$ & $67.73 \pm 0.25$ \\
Synthetic Multipath & $79.82 \pm 0.57$ & $66.90 \pm 0.51$ \\
Adversarial GRL~\cite{shen2024towards} & $80.63 \pm 0.37$ & $66.48 \pm 0.57$ \\
RIEI~\cite{zhang2025domain} & $72.80 \pm 1.03$ & $59.36 \pm 1.65$ \\
Feature Recombination~\cite{zhou2025disentangled} & $79.02 \pm 0.47$ & $65.24 \pm 0.35$ \\
\midrule
\textbf{\augdmix{}} & $\mathbf{87.36 \pm 0.31}$ & $\mathbf{74.92 \pm 0.27}$ \\
\bottomrule
\end{tabular*}
\end{table}

As reported in Table~\ref{tab:training_schemes}, \augdmix{} achieves the highest mean accuracies of 87.36\% in LoS and 74.92\% in NLoS, outperforming \stdce{} by 4.95\% and 4.51\%, whereas all five competing schemes underperform \stdce{}. Specifically, Isotropic Gaussian and Synthetic Multipath reduce mean NLoS accuracy from 70.41\% to 67.73\% and 66.90\%, respectively. Once \featres{} removes dominant multipath taps, undirected Gaussian noise or pre-equalization synthetic channels fail to match the post-equalization drift geometry and blur class boundaries. Similarly, Adversarial GRL~\cite{shen2024towards}, RIEI~\cite{zhang2025domain}, and Feature Recombination~\cite{zhou2025disentangled} lower NLoS accuracy to 66.48\%, 59.36\%, and 65.24\%. A likely reason is that enforcing invariance across receivers that share a single training site cannot anticipate multipath variations at unseen locations and may discard discriminative transmitter features. These results indicate that the gains of \augdmix{} stem from perturbing features along empirical drift directions measured across training recordings, rather than from generic perturbation or receiver-invariance regularization. Although these directions are measured at a single location, regularizing against post-equalization residual shifts also improves generalization to unseen locations.

\subsection{Effect of Multi-Receiver Collaborative Inference}\label{sec:exp_array_diversity}

We now evaluate multi-receiver collaborative inference as the number of collaborating ESP32 receivers varies over $R\in\{1,2,3\}$. All configurations share the same trained 1D-CNN and differ only in how many per-receiver probability vectors are combined via soft fusion in~\eqref{eq:array_fusion}. For $R=1$ and $R=2$, we report the mean accuracy across the three individual receivers and the three receiver pairs, respectively.

\begin{figure}[!t]
    \centering
    \subfloat[]{\includegraphics[width=3.4in]{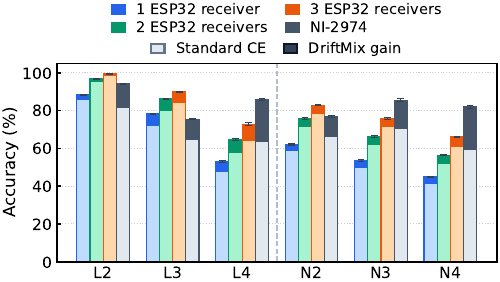}\label{fig:array_vs_ni_scenarios}}\\
    \subfloat[]{\includegraphics[width=1.70in]{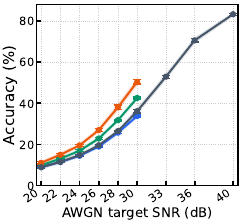}\label{fig:array_vs_ni_l4}}\hfill
    \subfloat[]{\includegraphics[width=1.70in]{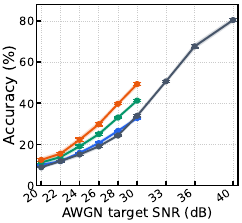}\label{fig:array_vs_ni_n4}}
    \caption{Accuracy of one, two, and three ESP32 receivers compared with the NI USRP-2974 reference SDR. (a) Accuracy across six indoor scenarios, where light bars indicate \stdce{} and dark bars show the additional gain from \augdmix{}. (b) and (c) Accuracy under \augdmix{} versus target SNR with synthetic AWGN at L4 and N4, respectively, following the legend in (a), where NI-2974 denotes the NI USRP-2974.}
    \label{fig:array_vs_ni}
\end{figure}

As shown in Fig.~\ref{fig:array_vs_ni}(a), identification accuracy increases monotonically with the number of collaborating receivers $R\in\{1,2,3\}$ across all six scenarios under both training schemes. Under \augdmix{}, increasing $R$ from one to two and three raises accuracy from 88.26\% to 96.82\% and 99.34\% at L2 and from 52.98\% to 64.72\% and 72.75\% at L4. In NLoS, accuracy rises from 53.58\% to 66.20\% and 75.88\% at N3 and from 45.01\% to 56.41\% and 66.07\% at N4. Under \stdce{}, N4 accuracy likewise improves from 41.56\% to 51.94\% and 60.95\%. Notably, the three-receiver gain over a single receiver under \augdmix{} is 11.08\% at the training position L2, where the fused accuracy already approaches saturation. It grows to 19.77\% at L4, 22.30\% at N3, and 21.06\% at N4, where receive SNRs are lower (Table~\ref{tab:dataset_stats}) and single-receiver accuracy is far from saturation. Collaborative soft fusion thus delivers larger gains in the more challenging low-SNR scenarios, where individual low-cost chips are least reliable.

\subsection{Performance Comparison with a Reference SDR}\label{sec:exp_cross_receiver}

\subsubsection{Accuracy at an Equal Number of Training Samples}

We next benchmark the low-cost three-receiver ESP32 system against the co-located high-end NI USRP-2974 SDR in Fig.~\ref{fig:array_vs_ni}(a) given the same number of training samples, i.e., 9,864 preamble waveforms per platform. Under \stdce{}, collaborative inference across the three spatially separated ESP32 receivers outperforms the single-antenna NI USRP-2974 in every scenario, achieving mean accuracies of 82.41\% in LoS and 70.41\% in NLoS compared with 70.11\% and 65.50\% for the SDR. Incorporating \augdmix{} further improves mean LoS and NLoS accuracies by 4.95\% and 4.51\% on the three-receiver ESP32 system and by 15.03\% and 15.88\% on the NI USRP-2974. \augdmix{} thus also mitigates overfitting to temporal drift on high-end SDR hardware.

With \augdmix{}, the three-receiver ESP32 system reaches 87.36\% mean LoS accuracy, exceeding the 85.14\% of the NI USRP-2974 by 2.22\%, while attaining 74.92\% mean NLoS accuracy versus 81.38\% for the SDR. Averaged across all six scenarios, its 81.14\% overall accuracy lies within 2.12\% of the 83.26\% of the high-end SDR. Under \augdmix{}, the SDR holds an advantage only at L4, N3, and N4, where the receive SNR gap between platforms widens to 7.3--9.2\,dB in Table~\ref{tab:dataset_stats}. This indicates that receive SNR becomes the primary limiting factor once temporal drift is compensated.

\subsubsection{Accuracy at Equal SNR}

To verify that the remaining gap at L4, N3, and N4 stems primarily from receive SNR, Figs.~\ref{fig:array_vs_ni}(b) and~\ref{fig:array_vs_ni}(c) evaluate the trained \augdmix{} classifiers at L4 and N4 under matched target SNRs. Following standard SNR-controlled evaluation~\cite{shen2024towards,zhang2025physical}, synthetic AWGN is added directly to the test preambles without retraining. Since synthetic noise can only degrade SNR below the native receive SNR, target SNRs span 20--30\,dB for both platforms and extend up to 40\,dB for the NI USRP-2974.

On the original recordings, a single ESP32 receiver trails the NI USRP-2974, reaching 52.98\% versus 85.96\% at L4 and 45.01\% versus 81.90\% at N4. Once receive SNRs are matched across 20--30\,dB, however, this single-receiver gap narrows to within 2.34\%. At a 30\,dB target SNR, an individual ESP32 receiver achieves 33.81\% at L4 and 32.85\% at N4 versus 36.15\% and 33.91\% for the NI USRP-2974. Fusing all three ESP32 receivers at 30\,dB boosts accuracy to 50.41\% at L4 and 49.34\% at N4, surpassing the single-antenna SDR by 14.26\% and 15.43\%. Fusion also narrows the L4-to-N4 gap of the three-receiver system from 6.68\% on the original data, namely 72.75\% versus 66.07\%, to 1.07\%. At matched SNR, an individual COTS ESP32 chip closely matches the high-end SDR in per-packet discrimination, while multi-receiver soft fusion provides substantial spatial-diversity gains that offset the elevated noise floor of low-cost front-ends.

\subsubsection{Cross-Receiver Transferability}\label{sec:exp_cross_transfer}

Changing the receiver between training and inference typically causes severe RFFI degradation due to mismatched front-end impairments~\cite{shen2024towards}. Accordingly, we evaluate zero-shot cross-receiver transfer by applying classifiers trained on the three ESP32 receivers directly to NI USRP-2974 packets without recalibration.

\begin{figure}[!t]
    \centering
    \includegraphics[width=3.4in]{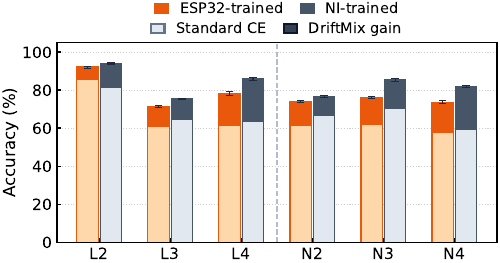}
    \caption{Zero-shot cross-receiver transfer to the NI USRP-2974 reference SDR across six indoor scenarios. ESP32-trained models are trained solely on the three ESP32 receivers and evaluated directly on NI packets, whereas NI-trained models are trained and tested on NI packets. Light bars denote \stdce{} and dark bars indicate the additional gain from \augdmix{}.}
    \label{fig:cross_hardware_transfer}
\end{figure}

As shown in Fig.~\ref{fig:cross_hardware_transfer}, classifiers trained on the ESP32 receivers transfer effectively zero-shot to the unseen NI USRP-2974 across all six scenarios. Under \stdce{} at L2, the ESP32-trained model attains 85.69\%, surpassing the 81.65\% of the native NI-trained model, which we attribute to multi-receiver diversity during training. Adding \augdmix{} consistently enhances zero-shot transfer in every scenario, yielding up to a 16.65\% improvement at L4 from 61.69\% to 78.34\%. With \augdmix{}, the transferred classifier achieves 92.15\% at L2 and 74.09\% at N2, within 1.89\% and 2.60\% of the native NI-trained models at 94.04\% and 76.69\%. At L4 and N3, it reaches 78.34\% versus 85.96\% and 76.17\% versus 85.56\%, respectively. Because the network never observes the NI USRP-2974 during training, this strong cross-platform transfer indicates that pooling \featres{} residuals across multiple COTS chips captures intrinsic transmitter impairments rather than receiver-specific artifacts.

\subsection{Cross-Day Temporal Stability}\label{sec:exp_robustness}

Finally, because low-cost transceivers and indoor environments can drift across days~\cite{shen2024towards,zhang2025physical}, we evaluate cross-day stability at the fixed position L2. Without any model update or recalibration, the L2-trained classifiers are evaluated directly on four L2 recordings collected on separate days at separations of 1, 5, 8, and 9 days from training, spanning 17 days before and after the training day. Ordered by time separation from training, these recordings contain 2,121, 2,625, 2,492, and 2,290 packets concurrently captured across the three ESP32 receivers, respectively, with the 1-day recording reusing the L2 test set in Table~\ref{tab:dataset_stats}.

\begin{figure}[!t]
\centering
\includegraphics[width=3.4in]{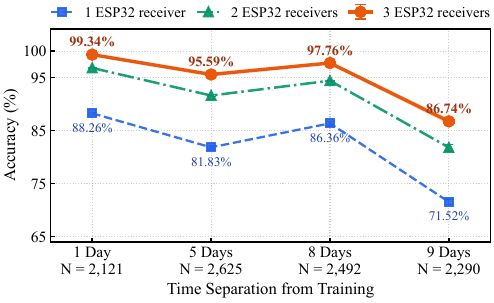}
\caption{Cross-day identification accuracy at L2 across four test recordings separated by 1, 5, 8, and 9 days from training with 1, 2, and 3 ESP32 receivers using \featres{} and \augdmix{}. The number under each separation is the number of test packets collected in that recording.}
\label{fig:cross_day}
\end{figure}

Figure~\ref{fig:cross_day} shows that while single-receiver accuracy fluctuates considerably across days, collaborative soft fusion consistently improves cross-day stability. An individual ESP32 receiver achieves 88.26\% at a 1-day separation and drops to 81.83\% at 5 days, 86.36\% at 8 days, and 71.52\% at 9 days. Fusing two receivers raises accuracy to 96.82\% at 1 day and 81.80\% at 9 days. With all three receivers collaborating, accuracy reaches 99.34\% at 1 day and remains above 95.5\% up to 8 days from training, namely 95.59\% at 5 days and 97.76\% at 8 days. It retains 86.74\% at 9 days without retraining, demonstrating robust cross-day authentication on low-cost COTS hardware.
\section{Related Work}\label{sec:related_work}

\subsection{Signal- and Training-Level Channel-Robust RFFI}
Because wireless channel variations far exceed minute analog transmitter impairments, deep learning classifiers trained directly on raw baseband waveforms tend to overfit location-specific multipath profiles and degrade sharply across unseen indoor environments~\cite{al2020exposing,saeif2023day,zhang2025physical}.

At the signal level, prior studies mitigate channel effects via time-frequency or spectral-quotient division~\cite{shen2021radio,fu2023deep,he2024quotient,he2024ofdm,luo2025channel}, centralized or differential log-power spectra~\cite{xing2023channel,tang2024causal,xie2026spectrum}, LTF delay-domain projection~\cite{kong2024csirff}, and joint STF-LTF features~\cite{xie2025channel2channel,xie2025spectral,qi2026wifi}. However, log-power and magnitude-only representations discard phase information~\cite{xing2023channel,tang2024causal,xie2025channel2channel,xie2025spectral,qi2026wifi,xie2026spectrum}, whereas LTF-only delay-domain projection~\cite{kong2024csirff} omits the preceding STF and the PA-induced nonlinear spectral regrowth on its null subcarriers.

At the training level, existing methods improve channel resilience through synthetic or post-equalization channel augmentation~\cite{soltani2020more,shen2022towards,pan2025residual}, multi-channel attentive fusion or semantic feature augmentation~\cite{zeng2023multi,cai2025semantic}, target-domain adaptation~\cite{zha2023cross,pan2024equalization}, and adversarial or disentangled domain-invariant learning~\cite{xie2023disentangled,shen2024towards,zhang2025domain,zhou2025disentangled,ma2025channel,cai2025domain,qi2026wifi}. Once dominant multipath taps are removed at the signal level, however, synthetic channel convolutions no longer match the residual post-equalization drift from weaker delay paths outside the retained tap window. Moreover, domain adaptation requires target-environment packets, while auxiliary regularizers that penalize differences across training receivers at a single site fail to anticipate multipath shifts at unseen locations (Section~\ref{sec:exp_training_methods}).

Unlike these standalone signal- or training-level designs, our framework couples dominant-channel equalization with online drift-aligned augmentation. \featres{} equalizes both the STF and LTF using the LTF-estimated dominant channel, suppressing indoor multipath while preserving complex-valued amplitude and phase impairments across both preamble fields. Building on these residuals, \augdmix{} counteracts temporal drift by augmenting features online along empirical drift directions pooled across legitimate transmitters without target-domain samples or auxiliary network branches.

\subsection{Receiver Platforms and Collaborative RFFI}
Most PHY RFFI systems rely on dedicated SDR platforms to capture raw baseband I/Q samples~\cite{brik2008wireless,merchant2018deep,sankhe2019no,hanna2022wisig,zhang2025physical}, whose cost limits large-scale deployment. To reduce receiver cost, several Wi-Fi studies extract fingerprints from LTF-derived CSI~\cite{kong2024csirff,kong2025deepcrf} or compressed beamforming feedback~\cite{meneghello2022deepcsi} on commercial network interface cards, while embedded RFFI has been explored on IEEE 802.15.4 microcontrollers~\cite{yan2024orf}. Nevertheless, commercial Wi-Fi CSI tools expose only processed LTF channel matrices rather than raw baseband waveforms, discarding fine-grained STF impairments. While open firmware such as ESP-SDR~\cite{espsdr} exposes raw preamble I/Q samples on low-cost COTS ESP32 chips, such boards suffer from stronger receiver impairments and elevated noise floors~\cite{saeif2023day,shen2024towards,huan2025llrf,yu2026multiphysics}. Prior studies leverage multi-antenna spatial diversity~\cite{xie2026spectrum}, collaborative multi-receiver inference~\cite{he2020cooperative,shen2024towards}, and cross-receiver domain generalization~\cite{zha2023cross,shen2024towards,zhang2025domain,zhou2025disentangled,cai2025domain} to combat fading and receiver distortion. However, these existing approaches still rely on costly single- or multi-antenna SDR platforms~\cite{he2020cooperative,shen2024towards,xie2026spectrum}.

In contrast, our work enables raw preamble RFFI on low-cost COTS Wi-Fi chips without an SDR gateway. Training one shared classifier on pooled multi-receiver residuals mitigates receiver-specific front-end bias, and soft fusion over per-packet class probabilities counters thermal noise via spatial diversity. Together, they enable three low-cost ESP32 chips to achieve accuracy comparable to a high-end reference SDR at an equal training sample count and to transfer zero-shot to the SDR without recalibration.

\section{Conclusion}\label{sec:conclusion}

This paper presents a channel-robust RFFI framework using low-cost COTS Wi-Fi chips. At the signal level, \featres{} equalizes both the STF and LTF using LTF-estimated dominant channel taps to suppress indoor multipath while preserving complex-valued transmitter impairments. At the training level, \augdmix{} mitigates temporal drift via online feature augmentation along empirical drift directions estimated from pooled multi-receiver recordings and shared across transmitters. At the system level, multi-receiver collaboration trains a single shared position-preserving 1D-CNN on pooled observations from multiple receivers and, at inference, combines their independent per-packet predictions via soft fusion. The classifier is trained on three recordings from 24 commercial ESP32-C5 transmitters at a single location. Three collaborating low-cost ESP32 receivers then achieve 99.34\% accuracy on a later same-location recording and remain above 95.5\% across separate days up to eight days from training without retraining. They also generalize across six LoS and NLoS indoor scenarios, outperforming the strongest baseline by up to 18.51\% in NLoS. Given the same number of training samples, this low-cost three-receiver system surpasses a high-end NI USRP-2974 SDR by 2.22\% in mean LoS accuracy and transfers zero-shot to the SDR at up to 92.15\% accuracy.

\bibliographystyle{IEEEtran}
\bibliography{IEEEabrv,ref}

\end{document}